\documentclass[aps,prd,reprint,superscriptaddress,amsmath,amssymb,floatfix]{revtex4-2}

\usepackage{graphicx}
\usepackage{booktabs}
\usepackage[hidelinks]{hyperref}

\hypersetup{
  pdftitle={FreeFlow: Reference-Free Flow Matching for Proton-Proton Hadronic Event Generation, Joint Conformal Uncertainty, and Bayesian Cross-Section Inference},
  pdfauthor={Yuhao Peng}
}

\begin{document}
\title{\texorpdfstring{FreeFlow: Reference-Free Flow Matching for Proton-Proton
Hadronic Event Generation, Joint Conformal Uncertainty, and Bayesian
Cross-Section Inference}{FreeFlow: Reference-Free Flow Matching for
Proton-Proton Hadronic Event Generation, Joint Conformal Uncertainty, and
Bayesian Cross-Section Inference}}

\author{Yuhao Peng}
\email{pngyuo@cug.edu.cn}
\affiliation{School of Mathematics and Physics, China University of Geosciences
(Wuhan), Wuhan, Hubei 430074, China; ORCID: 0009-0004-3302-9050}

\date{\today}

\begin{abstract}
Generative surrogates accelerate simulation-based inference when repeated
parameter queries require no additional target-point reference simulations.  We
present \textsc{FreeFlow}, a reference-free, species-decoupled optimal
transport conditional flow-matching framework for seven-class hadronic point
clouds in proton-proton collisions at $\sqrt{s}=7$~TeV.  The framework unifies
multiplicity and event-latent flow priors, a permutation-equivariant velocity
field, 32-dimensional Mahalanobis conformal uncertainty quantification, and
generator-native Bayesian cross-section inference.  Evaluated across three
seeds on an independent 18,000-event AMPT production spanning 12 cross-section
anchors $\sigma\in[0,3]$~mb, raw \textsc{FreeFlow} reproduces species-resolved
$p_T$, $|p_z|$, and multiplicity distributions, lowers 100-event species
$\mathrm{KS}_{\max}$ failure from $1.000$ to $0.189$ against a $0.183$ null,
and passes impact-binned non-inferiority with an excess of $-0.010$.  Paired
with a frozen cluster-dipole operator, all three seeds satisfy the intra-event
azimuthal and net-charge correlation gates.  At an unseen cross-section anchor
$\sigma=0.20$~mb omitted from training, raw generation achieves $-0.95\%$
multiplicity error and species $\mathrm{KS}_{\max}=0.0407$.
Leave-one-anchor-out conformal calibration transfers to unseen anchors with
$0.678$ and $0.950$ simultaneous 32D coverage at nominal $68\%$ and $95\%$
levels.  The generator-native posterior achieves a negative log-likelihood of
$2.131$, a median absolute error of $0.109$~mb, and a physical continuous ranked
probability score of $0.257$~mb, while raw \textsc{FreeFlow} reaches
$0.231$~mb with no detectable nonuniformity under 1,200-pool simulation-based
calibration.  Neural sampling takes $7.579$~ms per event on a Tesla T4 GPU,
$502.1$ times faster than AMPT.
\end{abstract}

\maketitle

\section{Introduction}
\label{sec:introduction}

Simulation-based inference (SBI) in high-energy nuclear and particle physics
relies on fast forward simulators to connect microscopic transport parameters
to multiparticle final states~\cite{mlreview,cranmer_sbi}.  Event-by-event
hadronic transport codes such as a multiphase transport (AMPT) model~\cite{ampt}, UrQMD~\cite{urqmd}, and
general-purpose Monte Carlo generators~\cite{pythia}
provide rich dynamical descriptions, yet their computational cost—seconds per
proton-proton (pp) event and orders of magnitude longer in heavy-ion
collisions—creates a major bottleneck for global Bayesian parameter
extraction~\cite{bayes_heavyion,bernhard2019,jetscape,deformation_sbi} and
systematic uncertainty quantification.

Deep generative models have rapidly emerged as promising event-level
surrogates across calorimeter showers~\cite{calogan,calo}, particle jets~\cite{efn,
particlenet,fpcd,epicgan,epicfm,pcjedi,pcdroid,flowmatching_jet}, Electron-Ion Collider
events~\cite{eic}, and heavy-ion collisions~\cite{heidi,heidi2,sadek}.  Point
cloud diffusion models such as PC-JeDi~\cite{pcjedi} and PC-Droid~\cite{pcdroid}
established permutation-equivariant generation of variable-length particle
sets, while equivariant flow-matching frameworks such as
EPiC-FM~\cite{epicfm} and jet flow matching~\cite{flowmatching_jet} showed that
optimal transport conditional flow matching
(OT-CFM)~\cite{flowmatching,otcfm} yields straighter integration trajectories
and faster deterministic ODE sampling than stochastic diffusion chains~\cite{ddpm,scoresde,ddim,nf_review}.

Despite strong forward fidelity, generative surrogates face a decisive
operational barrier when deployed inside parameter scans: if evaluating a new
physical parameter still requires generating reference events at that target
point for post-hoc quantile or transport calibration, the computational gain
vanishes precisely where emulation is needed most.  Recent heavy-ion
diffusion frameworks such as HEIDi~\cite{heidi,heidi2} addressed the forward
generation side of this challenge by discarding the event encoder at sampling
time and conditioning solely on a learned latent prior, while highlighting
explicit multiplicity-then-momentum factorization as a valuable next step.  A
complete SBI surrogate, however, must pair reference-free generation with
simultaneous multivariate predictive uncertainty that transfers across unseen
parameters and with an inverse posterior audited for internal calibration.

Here we introduce \textsc{FreeFlow}, a self-contained, reference-free
framework for seven-class hadronic point-cloud generation, joint conformal
uncertainty quantification, and Bayesian cross-section inference in pp
collisions at $\sqrt{s}=7$~TeV.  \textsc{FreeFlow} factorizes forward
generation into an explicit seven-species multiplicity flow prior, a
32-dimensional event-latent flow prior paired with a training-only auxiliary
event encoder, and a species-decoupled Set-Transformer (ISAB)~\cite{settransformer}
velocity field with adaptive layer normalization (AdaLN)~\cite{dit}.  Once
trained on 11 AMPT parton cross-section anchors, inference requires zero
target-anchor reference events.  We evaluate the framework across a cumulative
validation suite spanning species-resolved spectra, 100-event finite-sample
non-inferiority tests, intra-event correlation gates, a genuinely unseen
off-grid anchor ($\sigma=0.20$~mb), target-free leave-one-anchor-out (LOAO)
32-dimensional Mahalanobis conformal prediction~\cite{lei2018,cqr,conformal,vovk,conformal_shift}, and
generator-native Bayesian parameter recovery validated by strictly proper
scoring rules~\cite{gneiting2007} and zero-reuse simulation-based calibration
(SBC)~\cite{sbc}.  Relative to a baseline per-anchor calibrated DDIM
architecture benchmarked on the identical pp dataset, \textsc{FreeFlow}
eliminates target-point calibration entirely, accelerates neural sampling by
$4.7\times$ on identical Tesla T4 hardware, reduces uncalibrated 100-event
species $\mathrm{KS}_{\max}$ failure from $1.000$ to $0.189$, and collapses
discrete posterior uncertainty from the full $3.0$~mb prior width to sharp,
SBC-consistent credible intervals.

The remainder of this article is organized as follows.
Section~\ref{sec:architecture} describes the point-cloud representation, the
\textsc{FreeFlow} neural modules, and the post-generation recoil and
cluster-dipole operators.  Section~\ref{sec:setup} specifies the training
configuration, the independent evaluation production, and the cumulative gate
hierarchy.  Section~\ref{sec:forward} reports species-resolved physical
distributions, finite-sample audits, component ablations, Tesla T4 and CPU
sampling benchmarks, and the unseen off-grid $\sigma=0.20$~mb interpolation
test.  Section~\ref{sec:uq} develops the 32-output marginal and joint conformal
UQ.  Section~\ref{sec:bayes} presents generator-native Bayesian cross-section
inference and independent SBC.  Section~\ref{sec:discussion} synthesizes our
findings, states the primary scope boundaries concisely, and outlines the path
toward heavy-ion transfer.

\section{The FreeFlow Architecture}
\label{sec:architecture}

\begin{figure*}[t]
\centering
\includegraphics[width=0.96\textwidth]{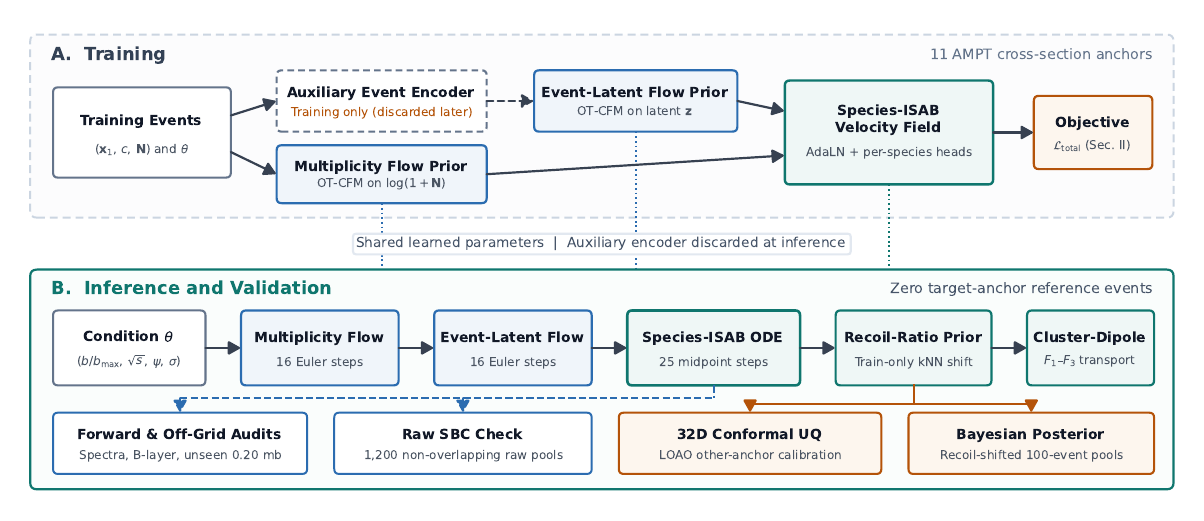}
\caption{Two-row training and inference architecture of \textsc{FreeFlow}.
(A) During training on 11 AMPT cross-section anchors, an auxiliary event
encoder maps ground-truth point clouds to a latent distribution that supervises
the event-latent flow prior, jointly trained with the multiplicity flow prior
and the species-ISAB velocity field under an OT-CFM and near-clean quantile
objective.  (B) At inference, the auxiliary encoder is discarded and zero
target-anchor reference events enter forward generation, recoil projection,
cluster-dipole transport, leave-one-anchor-out (LOAO) conformal UQ, or
generator-native Bayesian posterior training.  Distinct output branches route
raw ODE samples to forward/off-grid audits, recoil-shifted samples to Layer~3
UQ and the Layer~4 recoil-shifted posterior, and cluster-dipole-transported
samples to $F_1$--$F_3$ correlation gates.}
\label{fig:arch}
\end{figure*}

\subsection{Representation and Conditioning}
Each AMPT pp event at $\sqrt{s}=7$~TeV is encoded as a padded point cloud of
capacity $N_{\max}=700$ particles across seven hadronic classes:
$c_i\in\{0:\pi^+, 1:\pi^-, 2:\pi^0, 3:K^+, 4:K^-, 5:K_S^0/K^0,
6:\text{baryons}\}$, with padding slots marked $c_i=7$.  Transverse momenta
$(p_x,p_y)$ are standardized by training-set scales
$(\sigma_{p_x},\sigma_{p_y})=(0.5697,0.5684)$~GeV, and longitudinal momentum
$p_z$ is mapped through an invertible symmetric logarithm
$\operatorname{sgn}(p_z)\log(1+|p_z|/p_0)$ to compress the four-decade
dynamic range while preserving resolution near midrapidity.  Every event is
conditioned on the global vector $\theta=(b/b_{\max},
\sqrt{s}_{\mathrm{norm}}, \psi, \sigma_{\mathrm{enc}})\in\mathbb{R}^4$,
where $\sqrt{s}_{\mathrm{norm}}=0.9416$ corresponds to $7$~TeV, $b/b_{\max}$
is the normalized impact parameter, $\psi$ is the reaction-plane angle, and
$\sigma_{\mathrm{enc}}\in[0,1]$ encodes the AMPT parton-scattering cross
section $\sigma\in[0,3]$~mb.

\subsection{Multiplicity and Event-Latent Flow Priors}
\begin{table}[t]
\caption{Module summary of \textsc{FreeFlow} (762,363 total trainable neural
parameters).  The auxiliary event encoder is discarded at inference.}
\label{tab:arch}
\centering
\scriptsize
\setlength{\tabcolsep}{2.5pt}
\resizebox{\columnwidth}{!}{%
\begin{tabular}{lccc}
\toprule
Module & Input $\to$ Output & Architecture & Inference sampler \\
\midrule
Multiplicity flow prior  & $\theta\in\mathbb{R}^4\to\mathbf{u}\in\mathbb{R}^7$ & 3-layer ResMLP ($w=128$) & 16 Euler steps \\
Auxiliary event encoder  & $(\mathbf{x}_1,c)\to(\mu_z,\log\sigma_z^2)$ & Mean + attn pooling & \emph{Discarded} \\
Event-latent flow prior  & $(\theta,\mathbf{u})\to\mathbf{z}\in\mathbb{R}^{32}$ & ResMLP ($w=128$) & 16 Euler steps \\
Species-ISAB velocity    & $(\mathbf{x}_t,t,c,\mathbf{z},\theta)\to\mathbf{v}$ & $3\times$ ISAB ($d=96,m=16$) & 25 midpoint (50 NFE) \\
Recoil-ratio prior       & $(b,\sigma,N,\bar{p}_T)\to|\mathbf{R}|/\sum p_T$ & Train-only kNN & Direct shift \\
Cluster-dipole operator  & Cloud $\to$ cloud & Level-2 dipole & $K=40,\lambda=0.34$ \\
\bottomrule
\end{tabular}%
}
\end{table}

Figure~\ref{fig:arch} and Table~\ref{tab:arch} summarize the neural pipeline.
To eliminate target multiplicity priors, the multiplicity flow prior learns an
OT-CFM velocity field~\cite{flowmatching,otcfm} in log-multiplicity coordinates
$\mathbf{u}=\log(1+\mathbf{N})\in\mathbb{R}^7$ using a three-layer residual
MLP (hidden width 128, sinusoidal time embedding).  For
$\mathbf{u}_0\sim\mathcal{N}(0,I_7)$ and $t\sim U(0,1)$, the linear bridge
$\mathbf{u}_t=(1-t)\mathbf{u}_0+t\mathbf{u}_1$ is trained with
\begin{equation}
\mathcal{L}_{\mathrm{count}} = \mathbb{E}\!\left[\|\mathbf{v}_{\omega}(\mathbf{u}_t,t,\theta) - (\mathbf{u}_1-\mathbf{u}_0)\|_2^2 + 2 t^2 \mathcal{L}_{\mathrm{frac}}(\hat{\mathbf{u}}_1)\right],
\end{equation}
where $\hat{\mathbf{u}}_1=\mathbf{u}_t+(1-t)\mathbf{v}_{\omega}$,
$\hat{\mathbf{N}}=\max(0,\exp(\hat{\mathbf{u}}_1)-1)$, and
$\mathcal{L}_{\mathrm{frac}}$ penalizes Smooth-L1 deviations of the seven
species fractions $\hat{\mathbf{N}}/\sum_c \hat{N}_c$ together with a
twice-weighted combined neutral-kaon-plus-baryon fraction
$(\hat{N}_5+\hat{N}_6)/\sum_c \hat{N}_c$ in the validated three-seed
checkpoints (while every baryon-fraction evaluation metric audits class~$6$
exclusively).  At inference, continuous samples are rounded to nonnegative
integers and proportionally capped if $\sum_c N_c>700$.

During training, a permutation-invariant auxiliary event encoder (concatenated
mean and attention pooling over valid particles) maps each ground-truth point
cloud to $(\mu_z,\log\sigma_z^2)\in\mathbb{R}^{32}$ with KL weight $10^{-3}$,
while the event-latent flow prior learns $p(\mathbf{z}\mid\theta,\mathbf{u})$
via OT-CFM.  At inference, the auxiliary encoder is discarded and $\mathbf{z}$
is integrated from $\mathcal{N}(0,I_{32})$ using 16 Euler steps.

\subsection{Species-Decoupled Velocity Field and Time-Schedule Diagnostics}
Given sampled $\mathbf{N}$, particle slots are initialized with fixed species
labels $c_i\in\{0\dots 6\}$ and Gaussian noise
$\mathbf{x}_0\sim\mathcal{N}(0,I_3)$.  The velocity field
$\mathbf{v}_\phi(\mathbf{x}_t,t,c_i,\mathbf{z},\theta)$ comprises three
Induced Set Attention Blocks (ISAB)~\cite{settransformer} ($d=96$, $m=16$
inducing points, 4 attention heads) with species-conditioned
AdaLN~\cite{dit} and per-species linear output affine heads.  This decoupling
allows each hadronic species to retain an independent spectral slope and
longitudinal width without cross-species interference.

The joint training objective combines masked flow-matching MSE
$\mathcal{L}_{\mathrm{FM}}$ on $\mathbf{x}_1-\mathbf{x}_0$,
$1.5\,\mathcal{L}_{\mathrm{count}}$, $0.2\,\mathcal{L}_{\mathrm{latent}}$,
$10^{-3}\,\mathcal{L}_{\mathrm{KL}}$, and near-clean ($t>0.90$) per-species
1D sorted-$p_T/p_z$ Smooth-L1 quantile regularization (weight $0.1$) plus
$t^2$-weighted event $\bar{p}_T$, $p_z$-width, and recoil terms (weight $0.1$).
Applying one-step $\hat{\mathbf{x}}_1$ quantile penalties at intermediate
times $t\in[0.25,0.9]$ drives the learned endpoint estimator away from the
conditional-mean solution implied by the standard flow-matching MSE objective,
producing over-dispersed samples and inflating the integrated ODE $\bar{p}_T$
scale by $+32.5\%$.  Sampling $t\sim\mathrm{sigmoid}(\mathcal{N}(0,1))$ and
restricting quantile penalties to $t>0.90$ eliminates this inflation ($+3.0\%$
raw event-averaged $\bar{p}_T$, $0.484$ vs.\ $0.470$~GeV).  Production
inference integrates 25 second-order midpoint ODE steps (50 decoder NFEs).

\subsection{Train-Only Recoil Prior and Cluster-Dipole Transport}
To suppress excess random-walk net transverse momentum
$\mathbf{R}=\sum_{i=1}^N\mathbf{p}_{T,i}$ without target-anchor calibration,
we apply the common transverse shift
\begin{equation}
\mathbf{p}_{T,i} \leftarrow \mathbf{p}_{T,i} + \frac{\mathbf{R}_{\mathrm{pred}} - \sum_j \mathbf{p}_{T,j}}{N},
\end{equation}
targeting a dimensionless recoil ratio $|\mathbf{R}|/\sum p_T$ drawn from a
train-only kNN prior conditioned on
$(b/b_{\max},\sigma_{\mathrm{enc}},\log(1+N),\log(1+\bar{p}_T))$.  This shift
preserves pairwise vector differences $\mathbf{p}_{Ti}-\mathbf{p}_{Tj}$ while
slightly perturbing individual magnitudes $|p_{Ti}|$.  To restore intra-event
azimuthal and net-charge correlations ($F_1/F_2/F_3$), we apply a frozen
level-2 cluster-dipole transport operator ($K=40$, $\lambda=0.34$, dipole
strength $0.4$, pair fraction $0.55$) with fixed global charge fractions.

\section{Experimental Setup and Validation Protocol}
\label{sec:setup}

Three random seeds (42, 43, 44) are trained identically for 35 epochs (batch
size 64, AdamW~\cite{adamw}, cosine-decayed initial learning rate $1.5\times 10^{-3}$) on a
balanced 19,998-event AMPT pp training set ($\sqrt{s}=7$~TeV; baryon fraction
$13.28\%$, matched to the evaluation distribution $13.51\%$) on a 12-core CPU
node.  The generator training set contains
11 cross-section anchors,
\begin{equation}
\begin{aligned}
\sigma_{\mathrm{train}} \in \{&0, 0.1, 0.15, 0.17, 0.25, 0.5, \\
&1.0, 1.5, 2.0, 2.5, 3.0\}~\text{mb}.
\end{aligned}
\end{equation}
The twelfth anchor, $\sigma=0.20$~mb ($\sigma_{\mathrm{enc}}=0.3915$), is
omitted from generator training and serves as a genuine off-grid interpolation
test.  All evaluations use an independent, zero-overlap 18,000-event AMPT
production (all 12 anchors $\times$ 1,500 events), where $\sigma$ denotes the
AMPT parton cross-section parameter.  While generator weights never observe
$\sigma=0.20$~mb or any evaluation event, aggregate production summaries
informed architecture verification.

Validation proceeds through five cumulative gate layers designed to test both
aggregate fidelity and finite-sample statistical calibration.  At the relative
closure layer (A), eight aggregate observable gates are evaluated across all 12
anchors at 1,500 events per anchor (96 gates total) and compared against both
the matched development baseline ($39/96$ failures) and a same-source AMPT null
($46/96$).  At the intra-event correlation layer (F), we test the near-side
azimuthal excess ratio ($F_1$), away-side excess ratio ($F_2$), and
charged-meson net-charge Kolmogorov--Smirnov distance ($\mathrm{KS}\le 0.05$,
$F_3$).  At the finite-sample layer (B), each anchor is partitioned into five
disjoint 100-event blocks across three seeds (180 model blocks $\times$ 9
gates = 1,620 aggregate decisions, plus 7,200 impact-binned decisions) and
tested against 120 disjoint same-source null blocks (1,080 aggregate, 4,800
impact) at a $+0.05$ non-inferiority (NI) margin using 60-unit block-level
paired bootstrap 95\% confidence intervals (2,000 resamples); the high null
failure rates ($60.1\%$ aggregate, $91.0\%$ impact) arise from intentionally
stringent 100-event KS thresholds ($\le 0.08$).  At the regime-transfer layer
(C), we measure multiplicity-normalized Mahalanobis conformal generalization
between central ($b\le q_{60}$) and peripheral ($b>q_{60}$) events.  Finally,
layers D1/D2 (32-output conformal UQ) and P (generator-native Bayesian
posterior and SBC) are detailed in Secs.~\ref{sec:uq}--\ref{sec:bayes} and
Appendix~\ref{app:obs}.

\section{Physical Validation and Computational Performance}
\label{sec:forward}

\subsection{Species-Resolved Physical Distributions}
\begin{figure*}[t]
\centering
\includegraphics[width=0.92\textwidth]{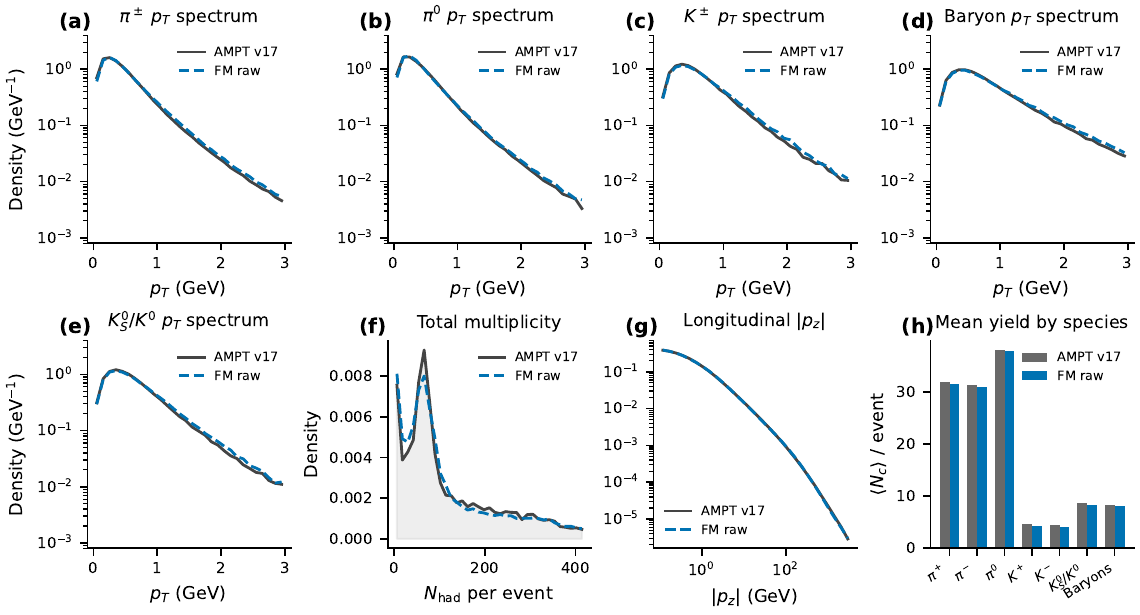}
\caption{Species-resolved physical observables on the held-out 18,000-event
AMPT production (seed 42, raw \textsc{FreeFlow} with zero target-anchor
calibration).  (a)--(e) Normalized $p_T$ spectra for $\pi^\pm$, $\pi^0$,
$K^\pm$, baryons, and $K_S^0/K^0$.  (f) Total hadronic multiplicity
distribution.  (g) Longitudinal $|p_z|$ spectrum on log--log axes.  (h) Mean
yield $\langle N_c\rangle$ per event across all seven classes.}
\label{fig:spectra}
\end{figure*}

Figure~\ref{fig:spectra} compares raw \textsc{FreeFlow} against the independent
AMPT production pooled over all 12 anchors.  Across all five $p_T$ spectra
($\pi^\pm$, $\pi^0$, $K^\pm$, baryons, and $K_S^0/K^0$), the uncalibrated
generator reproduces both the soft exponential slopes and the multi-GeV tails
over three orders of magnitude in probability density.  The total multiplicity
distribution captures the peripheral low-$N$ peak and the high-$N$ tail
[Fig.~\ref{fig:spectra}(f)], longitudinal $|p_z|$ tracks AMPT across four
decades from $0.1$ to $3,500$~GeV [Fig.~\ref{fig:spectra}(g)], and mean
per-event yields agree closely across all seven hadronic classes
[Fig.~\ref{fig:spectra}(h)].

\subsection{Relative Closure (A), Correlations (F), and 100-Event Blocks (B)}
\begin{table}[t]
\caption{Three-seed raw \textsc{FreeFlow} B-layer 100-event block failure
fractions on the held-out AMPT production (1,620 model vs.\ 1,080 null
aggregate decisions; $+0.05$ NI margin; 95\% block-bootstrap CIs).}
\label{tab:blayer}
\centering
\scriptsize
\setlength{\tabcolsep}{2.8pt}
\resizebox{\columnwidth}{!}{%
\begin{tabular}{lcccc}
\toprule
Gate family & Model & Null & Excess [95\% block CI] & DDIM raw \\
\midrule
$p_T$ dispersion        & 0.433 & 0.450 & $-0.017$ $[-0.142, +0.108]$ & --- \\
$p_T$ KS                & 0.850 & 0.800 & $+0.050$ $[-0.036, +0.139]$ & --- \\
Baryon fraction         & 0.589 & 0.567 & $+0.022$ $[-0.092, +0.136]$ & --- \\
Recoil mean             & 0.761 & 0.633 & $+0.128$ $[+0.022, +0.242]$ & --- \\
Recoil KS               & 1.000 & 0.858 & $+0.142$ $[+0.083, +0.200]$ & --- \\
$p_z$-width disp.       & 0.689 & 0.658 & $+0.031$ $[-0.081, +0.139]$ & --- \\
$p_z$-width KS          & 0.850 & 0.808 & $+0.042$ $[-0.047, +0.122]$ & --- \\
\textbf{Species $\mathrm{KS}_{\max}$} & \textbf{0.189} & \textbf{0.183} & \textbf{$+0.006$ $[-0.092, +0.097]$} & \textbf{1.000} \\
\textbf{Multiplicity}   & \textbf{0.267} & \textbf{0.450} & \textbf{$-0.183$ $[-0.294, -0.075]$} & --- \\
\midrule
Aggregate (inconcl.)    & 0.625 & 0.601 & $+0.024$ $[-0.018, +0.066]$ & $+0.147$ \\
\textbf{Impact (pass)}  & \textbf{0.900} & \textbf{0.910} & \textbf{$-0.010$ $[-0.020, +0.001]$} & $+0.007$ \\
\bottomrule
\end{tabular}%
}
\end{table}

\begin{figure}[t]
\centering
\includegraphics[width=\columnwidth]{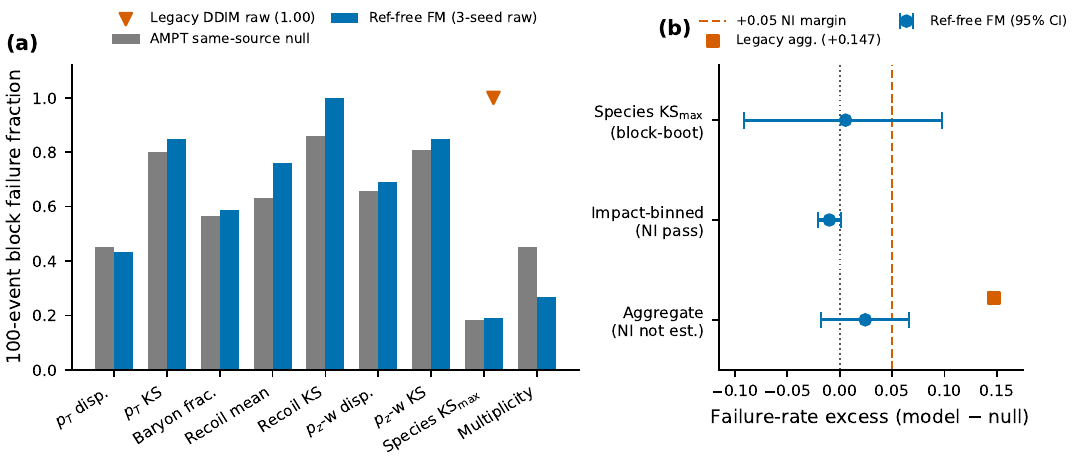}
\caption{100-event block B-layer comparison across three seeds.
(a) Family-wise failure fractions: raw \textsc{FreeFlow} lowers uncalibrated
DDIM $\mathrm{KS}_{\max}=1.000$ failure to $0.189$ (close in point estimate to
the $0.183$ null).  (b) Block-bootstrap 95\% CIs: impact-binned passes NI
($-0.010$), whereas aggregate NI is inconclusive ($+0.024$
$[-0.018,+0.066]$).}
\label{fig:blayer}
\end{figure}

Table~\ref{tab:blayer} and Fig.~\ref{fig:blayer} summarize the A, F, and B
results.  On the 96-gate A audit, seeds 43 and 44 pass directly with $33/96$
and $32/96$ failures (vs.\ $39/96$ development and $46/96$ null), while seed 42
records $41/96$ with zero significant regressions.  Paired with the frozen
cluster-dipole transport operator, all three seeds pass $F_1$, $F_2$, and $F_3$
simultaneously ($\mathrm{near}=0.865$, $\mathrm{away}=1.023$, net-charge
$\mathrm{KS}=0.0406\le 0.05$).  In the 100-event B audit, raw species
$\mathrm{KS}_{\max}$ failure drops from $1.000$ to $0.189$ (matching the
$0.183$ null in point estimate); multiplicity ($0.267$ vs.\ $0.450$) and
impact-binned overall failure ($0.900$ vs.\ $0.910$, excess $-0.010$
$[-0.020,+0.001]$) pass NI outright.  Aggregate excess improves from $+0.147$
to $+0.024$ ($[-0.018,+0.066]$), leaving aggregate NI inconclusive due to
recoil mean ($0.761$ vs.\ $0.633$) and recoil KS ($1.000$ vs.\ $0.858$).

\subsection{Component Ablation, Conservation Residuals, and Impact Transfer (C)}
\begin{table*}[t]
\caption{Component ablation and conservation residuals on the held-out AMPT
production (seed 42, 18,000 events) and Tesla T4 GPU / 12-core CPU neural
sampling benchmarks (batch size 64; AMPT baseline $3,805.6$~ms/event).  Here
$\langle\bar{p}_T\rangle_{\mathrm{ev}}$ is the event-averaged mean $p_T$, and
$\sigma_{p_z}$ is the mean event-level longitudinal momentum SD.  Timed neural
calls cover multiplicity flow, latent flow, and midpoint ODE integration.}
\label{tab:ablation}
\centering
\footnotesize
\begin{tabular}{lccccc}
\toprule
Configuration & $\langle\bar{p}_T\rangle_{\mathrm{ev}}$ (GeV) & $\sigma_{p_z}$ (GeV) & Recoil ratio & $\sigma_{\sum p_x}$ (GeV) & $F$ pass \\
\midrule
AMPT reference             & 0.470 & 844.4 & 0.0170 & 1.624 & --- \\
Raw \textsc{FreeFlow}      & 0.484 & 873.4 & 0.0323 & 1.670 & False \\
+ Recoil-ratio prior       & 0.484 & 873.4 & 0.0197 & 1.644 & False \\
+ Cluster-dipole transport & 0.484 & 873.4 & 0.0213 & 1.737 & \textbf{True} \\
\midrule
\multicolumn{6}{l}{\textbf{Neural sampling wall-clock timing (zero target-anchor calibration overhead):}} \\
Tesla T4 GPU (cold 0.285~s) & \multicolumn{2}{l}{10-step (20 NFE): $3.435$~ms/ev} & \multicolumn{2}{l}{25-step (50 NFE): $\mathbf{7.579}$~ms/ev ($\mathbf{502.1\times}$)} & 50-step: $14.412$~ms/ev \\
12-core CPU (cold 0.046~s)  & \multicolumn{2}{l}{10-step (20 NFE): $19.61$~ms/ev} & \multicolumn{2}{l}{25-step (50 NFE): $46.87$~ms/ev ($81.2\times$)} & 50-step: $112.18$~ms/ev \\
\bottomrule
\end{tabular}
\end{table*}

\begin{figure*}[t]
\centering
\includegraphics[width=0.84\textwidth]{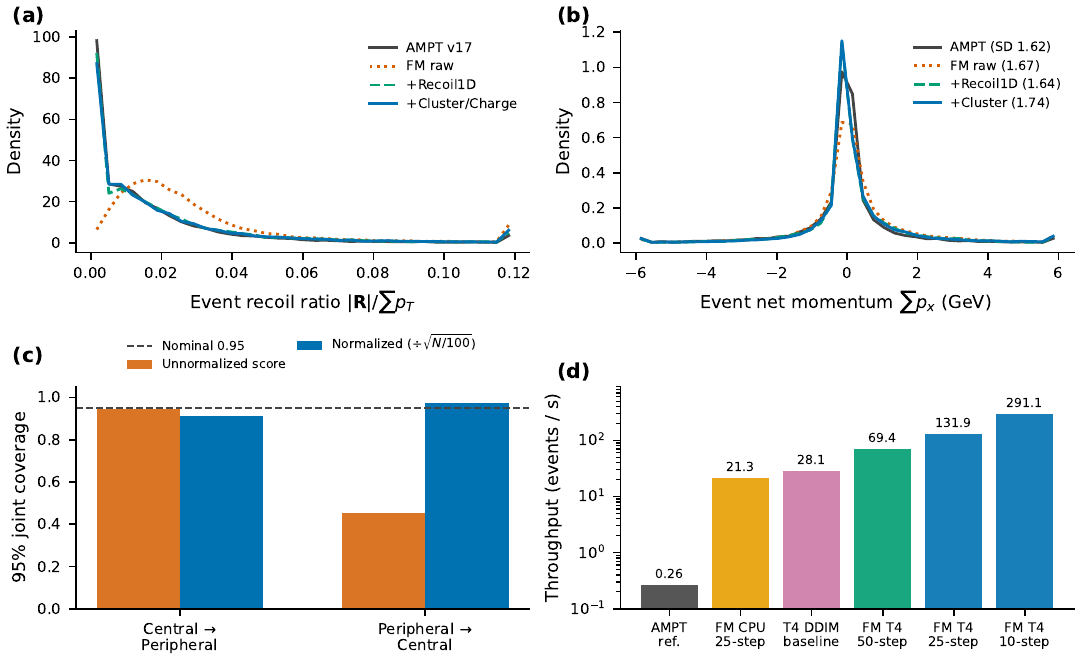}
\caption{Ablation diagnostics, C-layer generalization, and neural sampling
throughput.  (a) Event-level recoil ratio $|\mathbf{R}|/\sum p_T$ distribution.
(b) Net transverse momentum $\sum p_x$ residual (SDs in legend).  (c) Unseen
impact-regime 95\% joint coverage before and after multiplicity normalization
($\div\sqrt{N/100}$).  (d) Neural sampling throughput (events/s, log scale) on
Tesla T4 GPU and 12-core CPU versus AMPT and the matched T4 DDIM baseline.}
\label{fig:ablation}
\end{figure*}

Table~\ref{tab:ablation} and Fig.~\ref{fig:ablation} isolate each component.
Raw \textsc{FreeFlow} closely reproduces event-averaged
$\langle\bar{p}_T\rangle_{\mathrm{ev}}$ ($0.484$ vs.\ $0.470$~GeV) and
$\sigma_{p_z}$ ($873.4$ vs.\ $844.4$~GeV).  Adding the train-only recoil-ratio
prior lowers mean recoil ratio from $0.0323$ to $0.0197$ (vs.\ $0.0170$) and
$\sigma_{\sum p_x}$ to $1.644$~GeV (within $1.2\%$ of AMPT).  Applying the
cluster-dipole transport operator enables $F_1/F_2/F_3=\mathrm{true}$ while
slightly raising recoil ratio to $0.0213$; applying the recoil prior after
cluster-dipole transport also preserves $F_1/F_2/F_3=\mathrm{true}$ (net-charge
$\mathrm{KS}=0.0406$).

For unseen impact-regime generalization [Fig.~\ref{fig:ablation}(c)],
unnormalized Mahalanobis scores calibrated on central collisions ($b\le q_{60}$)
transfer to peripheral collisions at $0.821/0.947$, whereas
peripheral-to-central under-covers ($0.183/0.454$).  Dividing by $\sqrt{N/100}$
substantially mitigates this directional coverage collapse, reaching $0.912$
(central to peripheral) and $0.976$ (peripheral to central) at nominal 95\%
coverage.

\subsection{Neural Sampling Speed Benchmarks}
On a Colab Tesla T4 GPU (batch~64, cold start $0.285$~s;
Fig.~\ref{fig:ablation}(d)), the production 25-step midpoint ODE runs at
$7.579$~ms/event ($131.94$~ev/s, $502.1\times$ neural sampling speedup over
AMPT's $3,805.6$~ms/event and $4.7\times$ faster than the same-hardware T4 DDIM
baseline of $35.6$~ms/event).  The 10-step configuration reaches
$3.435$~ms/event ($291.09$~ev/s, $1,107.8\times$) as a timing operating point.
On a 12-core CPU node, the 25-step ODE executes at $46.87$~ms/event
($81.2\times$).  All timings measure neural sampling (multiplicity flow, latent
flow, and midpoint ODE integration), excluding CPU-side kNN recoil,
cluster-dipole transport, and host-device transfers.

\subsection{\texorpdfstring{Off-Grid Interpolation at Unseen $\sigma=0.20$~mb}{Off-Grid Interpolation at Unseen sigma = 0.20 mb}}
\begin{figure*}[t]
\centering
\includegraphics[width=0.86\textwidth]{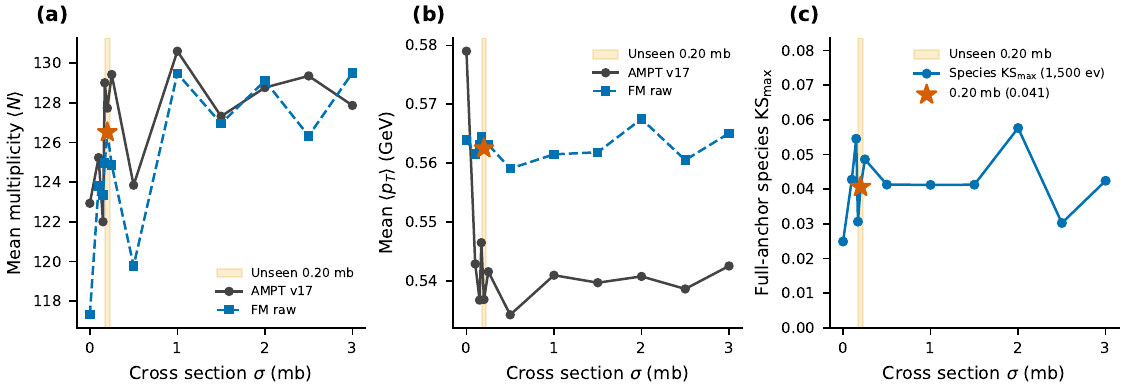}
\caption{Cross-section response across all 12 held-out anchors, highlighting
the unseen off-grid anchor $\sigma=0.20$~mb (shaded band and star).
(a) Mean multiplicity $\langle N\rangle(\sigma)$.  (b) Particle-pooled mean
$\langle p_T\rangle_{\mathrm{part}}(\sigma)$ (distinct from event-averaged
$\langle\bar{p}_T\rangle_{\mathrm{ev}}$ in Table~\ref{tab:ablation}; offset
varies near $\sigma=0$).  (c) Full-anchor (1,500-event) species
$\mathrm{KS}_{\max}$.}
\label{fig:offgrid}
\end{figure*}

\begin{table*}[t]
\caption{Audit of the genuinely unseen off-grid cross-section anchor
$\sigma=0.20$~mb ($\sigma_{\mathrm{enc}}=0.3915$, absent from generator
training; 1,500 held-out AMPT events, seed 42 raw \textsc{FreeFlow}).  Here
$\langle p_T\rangle_{\mathrm{part}}$ is the particle-pooled mean $p_T$ (larger
than event-averaged $\langle\bar{p}_T\rangle_{\mathrm{ev}}$ in
Table~\ref{tab:ablation} because high-multiplicity central events carry higher
$\langle p_T\rangle$).}
\label{tab:offgrid}
\centering
\footnotesize
\begin{tabular}{lccc}
\toprule
Observable / metric & Raw \textsc{FreeFlow} & AMPT ref. & Diff. / note \\
\midrule
Mean multiplicity $\langle N\rangle$      & 126.51 & 127.73 & $-0.95\%$ \\
$\langle p_T\rangle_{\mathrm{part}}$ (GeV) & 0.5625 & 0.5369 & $+4.8\%$ \\
Longitudinal width $\sigma_{p_z}$ (GeV)   & 851.8  & 825.4  & $+3.2\%$ \\
Recoil ratio $|\mathbf{R}|/\sum p_T$      & 0.0320 & 0.0184 & $+0.0136$ (raw) \\
Full-anchor species $\mathrm{KS}_{\max}$  & \textbf{0.0407} & --- & 7 classes \\
D2 split 32D cov.\ (68\% / 95\%)          & \textbf{0.647 / 0.948} & --- & 750/750 split \\
\bottomrule
\end{tabular}
\end{table*}

Because $\sigma=0.20$~mb is completely excluded from the 11-anchor generator
training grid, Table~\ref{tab:offgrid} and Fig.~\ref{fig:offgrid} directly test
conditional interpolation in parameter space.  Raw \textsc{FreeFlow} captures
the non-monotonic multiplicity transition across $0.10$--$0.25$~mb, reproducing
$\langle N\rangle$ at $\sigma=0.20$~mb within $-0.95\%$ ($126.51$ vs.\
$127.73$), $\sigma_{p_z}$ within $+3.2\%$, and full-anchor species
$\mathrm{KS}_{\max}$ at $0.0407$—comparable to the 11 trained anchors
[Fig.~\ref{fig:offgrid}(c)].  Under 32D split conformal calibration,
$\sigma=0.20$~mb achieves $0.647/0.948$ simultaneous coverage.  Note the exact
estimator distinction: Table~\ref{tab:ablation} reports the event-averaged
$\langle\bar{p}_T\rangle_{\mathrm{ev}}$ ($0.470$ vs.\ $0.484$~GeV), whereas
Table~\ref{tab:offgrid} and Fig.~\ref{fig:offgrid}(b) report the
particle-pooled $\langle p_T\rangle_{\mathrm{part}}$ ($0.537$ vs.\
$0.563$~GeV), which weights high-multiplicity events proportionally to yield.

\section{Full 32-Output Marginal and Joint Conformal UQ (D1, D2)}
\label{sec:uq}

\begin{table*}[t]
\caption{32-output uncertainty quantification: target-calibrated split
(750/750) vs.\ target-free leave-one-anchor-out (LOAO, zero target reference
events).}
\label{tab:uq}
\centering
\footnotesize
\begin{tabular}{lccc}
\toprule
Metric & DDIM 32D & Split (750) & \textbf{LOAO (free)} \\
\midrule
D1 mean cov.\ (68\% / 95\%)       & 0.900 / 0.981 & 0.718 / 0.955 & --- \\
D1 min cov.\ (68\% / 95\%)        & 0.667 / 0.857 & \textbf{0.621 / 0.921} & --- \\
\midrule
D2 mean joint cov.\ (68\% / 95\%) & 0.313 / 0.790 & 0.676 / 0.953 & \textbf{0.678 / 0.950} \\
D2 min anchor joint cov.          & 0.102 / 0.657 & 0.639 / 0.936 & \textbf{0.662 / 0.921} \\
D2 exact proj.\ width95 (SD)      & ---           & 15.83         & \textbf{15.87} \\
D2 whitened diam.\ 95 (SD)        & 11.4--19.4    & 2.67          & 2.68 \\
\bottomrule
\end{tabular}
\end{table*}

\begin{figure}[t]
\centering
\includegraphics[width=\columnwidth]{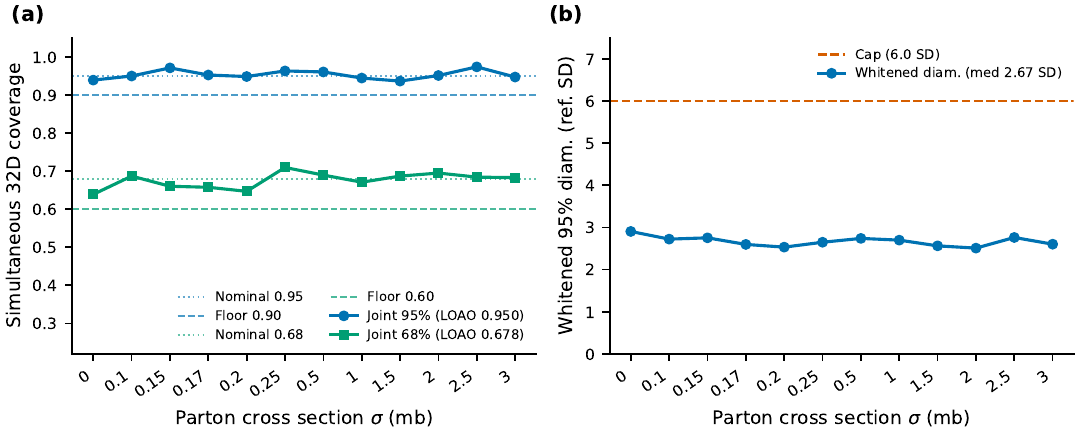}
\caption{Full 32-output simultaneous Mahalanobis conformal UQ across all 12
anchors.  (a) Per-anchor joint coverage stays above the $0.60/0.90$ floors and
tracks nominal $0.68/0.95$ lines, matching target-free LOAO ($0.678/0.950$).
(b) Dimension-normalized whitened 95\% diameter ($2q_{0.95}/\sqrt{32}$)
remains bounded near $2.67$~SD.}
\label{fig:uq}
\end{figure}

For each observable vector $y\in\mathbb{R}^{32}$ (Appendix~\ref{app:obs},
zero-count species moments set to $0.0$), we standardize
$z_\theta(y)=(y-\mu_\theta)/\sigma_\theta$ using \textsc{FreeFlow}-generated
centers and scales, form the regularized covariance
$\widetilde{\Sigma}_\theta=\mathrm{Cov}(z_\theta)+0.05I_{32}$ (mean effective
rank $2.35$, reflecting strong multiplicity--bin correlations), and define the
Mahalanobis conformity score
\begin{equation}
\begin{aligned}
s_\theta(y) &= \sqrt{z_\theta(y)^T \widetilde{\Sigma}_\theta^{-1} z_\theta(y)}, \\
\mathcal{C}_{1-\alpha}(\theta) &= \{y : s_\theta(y) \le q_{1-\alpha}\},
\end{aligned}
\end{equation}
where $q_{1-\alpha}$ is the $\lceil(n_{\mathrm{cal}}+1)(1-\alpha)\rceil$-th
ordered calibration score~\cite{lei2018,conformal,vovk}.  We report both the exact
coordinate-aligned projection width
$W_j = 2 q_{1-\alpha}\sqrt{\widetilde{\Sigma}_{\theta,jj}}\,\sigma_{\theta,j}/\sigma_{\mathrm{ref},j}$
and the dimension-normalized whitened diameter $2q_{1-\alpha}/\sqrt{32}$.

Table~\ref{tab:uq} and Fig.~\ref{fig:uq} compare target-calibrated (750/750
split) and target-free LOAO conformal UQ (freezing $q_{1-\alpha}$ on the other
11 anchors and testing on all 1,500 events of the held-out 12th anchor).
Target-free LOAO achieves $0.678/0.950$ mean simultaneous 32D coverage
(minimum $0.662/0.921$, exact projection width $15.87$~SD, whitened diameter
$2.68$~SD), demonstrating empirical transfer of calibrated joint predictive
uncertainty without target-point reference calibration.

\section{Generator-Native Bayesian Inference and SBC (P)}
\label{sec:bayes}

\begin{table*}[t]
\caption{Generator-native Bayesian posterior over the 12 discrete $\sigma$
anchors vs.\ prior-only and direct AMPT 5-fold CV baselines, evaluated with
strictly proper scoring rules~\cite{gneiting2007} (physical CRPS in mb and
normalized RPS).}
\label{tab:bayes}
\centering
\footnotesize
\begin{tabular}{lcccccc}
\toprule
Method / split & NLL & CRPS (mb) & RPS & Cov95 & W95 (mb) & MedAE (mb) \\
\midrule
Prior-only baseline         & 2.485 & 0.534 & 0.1655 & ---   & ---  & 0.788 \\
AMPT 5-fold oracle          & 2.224 & 0.241 & 0.0699 & ---   & ---  & 0.185 \\
\textbf{FreeFlow 100-ev (recoil)} & \textbf{2.131} & 0.257 & \textbf{0.0679} & \textbf{0.983} & \textbf{1.35} & \textbf{0.109} \\
Raw \textsc{FreeFlow} (100-ev)    & ---   & \textbf{0.231} & ---    & ---   & ---  & 0.120 \\
\textsc{FreeFlow} tempered (1,500-ev) & --- & --- & --- & 0.917 & 0.225 & \textbf{0.054} \\
DDIM surrogate baseline     & --- & --- & --- & 0.967 & 3.00 & 0.711 \\
\bottomrule
\end{tabular}
\end{table*}

\begin{figure}[t]
\centering
\includegraphics[width=\columnwidth]{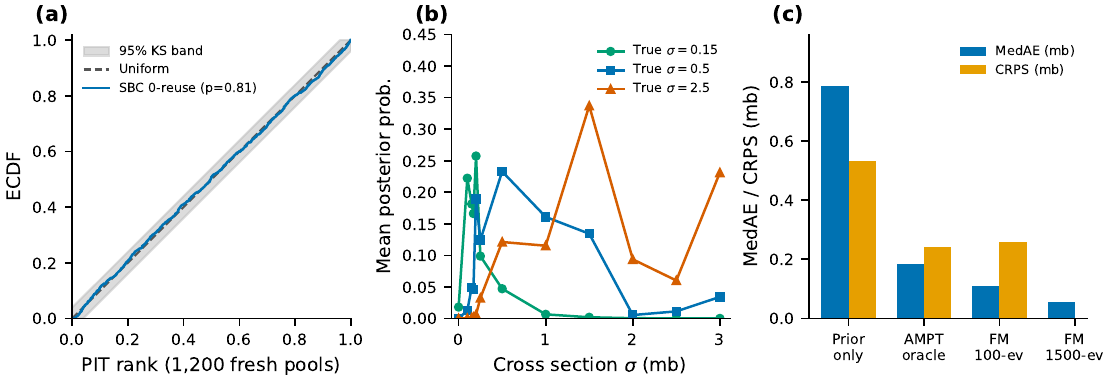}
\caption{Generator-native Bayesian posterior validation.  (a) 1,200 strictly
non-overlapping SBC draws (from 122,400 fresh raw \textsc{FreeFlow} events,
zero event reuse) lie inside the 95\% Kolmogorov band ($\mathrm{KS}=0.0183$,
nominal two-sided $p=0.809$).  (b) Mean 100-event posteriors plotted at
physical $\sigma$ spacing for $\sigma\in\{0.15, 0.5, 2.5\}$~mb.  (c) MedAE and
physical CRPS (mb) relative to prior-only and AMPT 5-fold oracle baselines.}
\label{fig:sbc}
\end{figure}

We place a uniform discrete prior $\pi(a)=1/12$ over the 12 declared $\sigma$
anchors and train an L2-regularized multinomial logistic posterior ($C=0.5$)
over 64-dimensional 100-event pool summaries (means and SDs of the 32
observables) exclusively on the first 750 \textsc{FreeFlow}-generated events
per anchor across seeds 42--44.

For independent internal calibration validation (SBC~\cite{sbc}), we generate
a fresh stream of $3\text{ seeds}\times 12\text{ anchors}\times 34\text{ pools}
\times 100\text{ events}=122{,}400$ raw \textsc{FreeFlow} events stratified
uniformly across all 12 anchors, form $1,224$ strictly non-overlapping
100-event pools (zero reuse), and retain the first $1,200$ pools ($120,000$
events; trailing $24$ pools = $2,400$ events truncated).  Evaluated against the
matched raw \textsc{FreeFlow} posterior, randomized PIT ranks yield
$\mathrm{KS}=0.0183$ (conventional nominal two-sided $p=0.809$ under the
stratified design, Fig.~\ref{fig:sbc}(a)), with conservative $0.727/0.967$
coverage, $0.90$~mb median 95\% width, and $0.105$~mb MedAE.

On 180 unseen 100-event pools from the held-out AMPT production
(Table~\ref{tab:bayes}, Fig.~\ref{fig:sbc}(b)--(c)), the recoil-shifted
posterior achieves $\mathrm{NLL}=2.131$, $\mathrm{RPS}=0.0679$,
$\mathrm{MedAE}=0.109$~mb, physical $\mathrm{CRPS}=0.257$~mb, and $0.983$ 95\%
coverage at $1.35$~mb width—substantially outperforming the prior-only baseline
($\mathrm{NLL}=2.485$, $\mathrm{CRPS}=0.534$~mb, $\mathrm{MedAE}=0.788$~mb)
and competing closely with the direct 5-fold AMPT oracle
($\mathrm{NLL}=2.224$, $\mathrm{CRPS}=0.241$~mb, $\mathrm{MedAE}=0.185$~mb).
Raw \textsc{FreeFlow} attains the lowest physical CRPS ($0.231$~mb,
$\mathrm{MedAE}=0.120$~mb).  Under tempered 1,500-event aggregation ($3\times$
mean log-probability across 15 disjoint blocks), the posterior sharpens to
$\mathrm{MedAE}=0.054$~mb, $0.225$~mb width, and $11/12$ coverage.  A 6-point
leave-one-$\sigma$-out continuous Ridge test
($\sigma\in\{0.15,0.2,0.5,1.0,1.5,2.0\}$~mb) gives $0.989$ coverage and
$0.332$~mb MedAE, reflecting wider uncertainty for continuous off-grid
recovery.

\section{Discussion and Outlook}
\label{sec:discussion}

\textsc{FreeFlow} replaces per-anchor target calibration with a unified,
reference-free flow-matching architecture tailored for simulation-based
inference in high-energy collisions.  Its core contribution is closing the full
forward-to-inverse loop without target-point reference simulations: an explicit
multiplicity-and-latent factorization coupled to species-decoupled OT-CFM
reproduces seven-class hadronic spectra across 12 cross-section anchors
(including genuine off-grid interpolation at $\sigma=0.20$~mb with $-0.95\%$
multiplicity error and full-anchor species $\mathrm{KS}_{\max}=0.0407$),
transfers calibrated 32-dimensional simultaneous conformal regions to unseen
anchors (LOAO $0.678/0.950$), supports SBC-audited Bayesian cross-section
recovery ($\mathrm{KS}=0.0183$, nominal $p=0.809$, $\mathrm{MedAE}=0.109$~mb,
competitive with a direct 5-fold AMPT oracle), and accelerates neural sampling
by $502.1\times$ on a Tesla T4 GPU ($7.579$~ms/event)~\cite{eventnet_uq,
bayesian_generator_uq}.

The main operating boundaries of the present pp benchmark at $\sqrt{s}=7$~TeV
are aggregate 100-event recoil residuals ($\Delta_{\mathrm{recoil,KS}}=+0.142$
$[+0.083,+0.200]$), broad exact coordinate-aligned 32D projection widths
($15.87$~SD), and seven-class baryon/antibaryon aggregation alongside the
historical combined $K_S^0/K^0$-plus-baryon fraction regularizer used in the
validated checkpoints.  Each has a direct algorithmic remedy: replacing the 1D
kNN recoil-ratio prior with a conditional vector-recoil flow will model the
full event-level momentum-balance distribution directly, while adaptive
anisotropic conformal scaling can tighten per-observable projection widths
without sacrificing joint coverage.  Building on these upgrades, future work
will extend \textsc{FreeFlow} to pPb and Au--Au heavy-ion collisions with
explicit baryon/charge splitting, direct diffusion baselines, and dedicated
audits of collective flow harmonics ($v_2,v_3$) and long-range two-particle
correlations.

\appendix
\section{32 Declared Observables, Scoring Formulas, and Reproducibility Manifest}
\label{app:obs}

The 32-output vector $y\in\mathbb{R}^{32}$ used in D1, D2, and P comprises:
4 global observables (total multiplicity $N$, event-level $\bar{p}_T$,
event-level $\sigma_{p_z}$, and recoil ratio $|\mathbf{R}|/\sum p_T$); 12
species-resolved observables (count, mean $p_T$, and $\sigma_{p_z}$ for grouped
charged pions, neutral pions, charged kaons, and baryons, with zero-count
moments set to $0.0$); 8 transverse-momentum histogram bins; and 8 longitudinal
$|p_z|$ histogram bins.  The entropy effective rank of the regularized
covariance $\widetilde{\Sigma}_\theta$ is
$\exp(-\sum_k \tilde{\lambda}_k \ln\tilde{\lambda}_k)$ for normalized
eigenvalues $\tilde{\lambda}_k$.  Physical CRPS (mb) and normalized RPS over
the ordered discrete grid $\sigma_0<\dots<\sigma_{11}$ are defined as
$\mathrm{CRPS}=\sum_{k=0}^{10}(F_k-\mathbb{I}[k\ge y])^2(\sigma_{k+1}-\sigma_k)$
and $\mathrm{RPS}=\frac{1}{12}\sum_{k=0}^{10}(F_k-\mathbb{I}[k\ge y])^2$,
where $F_k=\sum_{j\le k}p_j$ is the discrete posterior CDF and $y\in\{0,\dots,11\}$
is the observed anchor index.

The reproducibility archive at
\href{https://doi.org/10.5281/zenodo.25237201}{doi:10.5281/zenodo.25237201}
provides the \textsc{FreeFlow} training, evaluation, and plotting code, the
validated model checkpoint and Google Colab Tesla T4 GPU sampling benchmark,
the manuscript sources, and SHA-256 verification manifests.

\begin{acknowledgments}
The author acknowledges computational resources on the institutional HEP
cluster and Google Colab Tesla T4 runtime used for GPU timing measurements.
Code, frozen checkpoints, audit tables, and the Colab T4 benchmark bundle are
archived on Zenodo at
\href{https://doi.org/10.5281/zenodo.25237201}{doi:10.5281/zenodo.25237201}.
\end{acknowledgments}

\end{document}